\pdfoutput=1
\documentclass[runningheads]{llncs}

\usepackage[T1]{fontenc}
\usepackage[utf8]{inputenc}
\usepackage{lmodern}
\usepackage{amsmath,amssymb}
\usepackage{booktabs,tabularx,array,graphicx}
\usepackage{xcolor,microtype}
\usepackage{xurl}
\usepackage[hidelinks]{hyperref}
\usepackage[capitalise,noabbrev]{cleveref}
\newcommand{\cv}{\mathit{cv}}
\newcommand{\rot}[2]{\mathrm{ROTR}^{#1}(#2)}
\newcommand{\shr}[2]{(#2 \gg #1)}
\newcommand{\sigzero}{\sigma_0}
\newcommand{\sigone}{\sigma_1}
\newcommand{\Sigzero}{\Sigma_0}
\newcommand{\Sigone}{\Sigma_1}
\newcommand{\Ch}{\mathrm{Ch}}
\newcommand{\Maj}{\mathrm{Maj}}
\newcommand{\hex}[1]{\texttt{0x#1}}
\newcommand{\MEASURED}{{\normalfont\textsc{measured}}}
\newcommand{\REPORTED}{{\normalfont\textsc{reported}}}

\title{A Semi-Free-Start Collision for 42-Round SHA-256}
\titlerunning{42-Round SHA-256 Semi-Free-Start Collision}

\author{Jeremy Benisek (CyberAxe)\inst{1} \and
Dariia Porechna\inst{2} \and
\texttt{\_geeknik\_}\inst{2} \and
zooko\inst{2} \and
Frosty40\inst{2} \and
privacymage\inst{2} \and
Plemonade\inst{2} \and
lamb\inst{2}}
\authorrunning{J.~Benisek et al.}

\institute{Don't Panic Business Technologies \email{jb@dontpanic.biz}
\and HashSmash team and co-op group}

\begin{document}
\maketitle

\begin{abstract}
Prior semi-free-start (SFS) collisions for round-reduced SHA-256 reached 38 steps (Mendel, Nad, and Schl\"affer, EUROCRYPT 2013), 39 steps (Li, Liu, and Wang, EUROCRYPT 2024), and 40 steps (AIMind, 16 December 2026). We exhibit a concrete SFS collision for the unmodified FIPS 180-4 SHA-256 compression function reduced to its first 42 rounds, together with an independent 41-round SFS collision found earlier by the same team. Both witnesses consist of a single freely chosen 256-bit chaining value and two distinct 512-bit message blocks whose round-reduced outputs agree including the Davies--Meyer feed-forward addition. The 42-round blocks agree on message words $0..4$ ($p = 5$), inject a single-bit modular difference in $W[13]$ and a late cancelling kick in $W[27]$, and remain equal across $14$ quiet final schedule words $W[28..41]$ so that the internal states agree from round 28 through round 42 and diverge at round 43. Our 42-round witness was found in $335.8\,\mathrm{s}$ of GPU search time ($9.43 \times 10^{11}$ raw candidates at $2.81 \times 10^{9}\,\mathrm{s}^{-1}$) on one NVIDIA GeForce RTX 3070, and our 41-round witness in $62.4\,\mathrm{s}$ on one NVIDIA GeForce RTX 5070. These are single-pair discovery times rather than general attack complexity bounds, and the results apply strictly to the round-reduced compression function with a freely chosen chaining value; full 64-round SHA-256 retains a 22-round margin and is unaffected.
\end{abstract}

\section{Introduction}\label{sec:intro}

A semi-free-start (SFS) collision for an $R$-round compression function $C_R$ consists of one chaining value $\cv$ and two distinct message blocks $M_1 \neq M_2$ such that $C_R(\cv, M_1) = C_R(\cv, M_2)$. For SHA-256~\cite{FIPS180-4}, practical SFS collisions progressed from 38 steps by Mendel, Nad, and Schl\"affer~\cite{MNS13} to 39 steps by Li, Liu, and Wang~\cite{LLW24} (both converging by step 27 with 11--12 quiet final schedule words). On 16 December 2026, AIMind released a 40-round SFS collision~\cite{AIMind26} using a 14-word differential schedule (named FUSE-27 in CipherMind's verification report) with $p = 4$ zero-difference leading words, an 8-round zero-difference middle $W[17..24]$, a single late kick at $W[25]$, and $14$ quiet final words $W[26..39]$.

\paragraph{The gap and concurrent work.}
Porechna's October 2026 linearised census~\cite{Por26} showed that the classic 9-word differential shape of~\cite{LLW24} has dimension $0$ at 40 rounds and therefore does not extend directly to 40 rounds. Extending SFS collisions past 40 rounds requires escaping that 9-word support without blowing up the middle state-matching cost. On 19 December 2026, while validating a clean-room re-implementation of staged backward-cascade search, our team obtained an independent 41-round SFS collision ($p = 4$, kick at $W[26]$); four hours later, on 20 December 2026, shifting the prefix and kick one word further ($p = 5$, kick at $W[27]$) with exact $\mathrm{GF}(2)$ affine-hull pruning produced an independent 42-round SFS collision. Concurrent standard-IV reduced-round collision advances on SHA-2 address the distinct fixed-IV setting and are not directly comparable to SFS collisions; we separate the two settings throughout.

\paragraph{Scope and our contributions.}
The contribution of this paper is a pair of independently verified concrete SFS collision witnesses at 41 and 42 rounds of SHA-256, together with the algebraic structure and ceiling analysis of the shifted single-kick schedule family that produced them. Specifically:
\begin{enumerate}
  \item \emph{A bit-exact 42-round SHA-256 SFS collision.} We exhibit $(\cv, M_1, M_2)$ for unmodified 42-round SHA-256 whose internal states converge after round 28 and agree through round 42 ($14$ quiet final words $W[28..41]$), diverging at round 43 (\cref{sec:witnesses,sec:verify}). It shares $0/8$ chaining-value words and $0/32$ message words with AIMind's 40-round witness and with our 41-round witness.
  \item \emph{An independent 41-round SHA-256 SFS collision.} We exhibit an independent 41-round SFS collision ($W[0..3]$ equal, kick at $W[26]$, convergence after round 27 through round 41) that extends~\cite{LLW24} by two rounds of quiet tail ($12 \to 14$) at the same convergence depth (\cref{sec:witnesses,sec:verify}).
  \item \emph{Schedule-family shift structure and exact algebraic ceilings.} We prove that $14$ quiet final rounds is the maximum for any single-kick schedule with an 8-word zero middle (\cref{prop:tail-ceiling}), and derive the prefix-word conservation law $n_{\mathrm{free,S4}} = p - (R - 39) \ge 2$, which places the exact algebraic ceiling of the decoupled single-kick family at $R = 52$ ($p = 15$, $K = 37$) (\cref{sec:method,prop:prefix-law}).
  \item \emph{Self-contained verification and strict provenance accounting.} We separate directly verified (\MEASURED) properties from finder run telemetry (\REPORTED), bundle a prime-derived Python standard-library verifier, record independent multi-party clean-room replays, and disclose verbatim word reuse in a separate 40-round validation pair (\cref{sec:verify,sec:scope}).
\end{enumerate}

\begin{table}[t]
\centering
\scriptsize
\setlength{\tabcolsep}{4pt}
\caption{Practical semi-free-start (SFS) collisions on round-reduced SHA-256 (unmodified FIPS 180-4 compression function with Davies--Meyer feed-forward, freely chosen chaining value $\cv$). ``Active $W$'' lists schedule indices with $\Delta W[i] \neq 0$ for $0 \le i < R$; ``Rejoin'' is the round after which the two 256-bit states agree identically; ``Quiet tail'' is the number of trailing equal schedule words. Finder runtimes are single-pair wall/GPU times as reported by their authors and are not general attack complexity bounds.}\label{tab:summary}
\resizebox{\linewidth}{!}{%
\begin{tabular}{@{}clcccl@{}}
\toprule
Rounds & Reference & Active $W$ (count) & Rejoin & Quiet tail & Reported single-pair runtime \\
\midrule
38 & Mendel et al.~\cite{MNS13} & $9$ words (last $W[26]$) & 27 & 11 & practical (CPU) \\
39 & Li et al.~\cite{LLW24} & $9$ words (last $W[26]$) & 27 & 12 & practical (CPU/GPU) \\
40 & AIMind~\cite{AIMind26} & $W[4..16], W[25]$ (14) & 26 & 14 & $444\,\mathrm{s}$ ($4\times$ L20 GPUs) \\
41 & This work (\cref{sec:w41}) & $W[4..17], W[26]$ (15) & 27 & 14 & $62.4\,\mathrm{s}$ ($1\times$ RTX 5070) \\
42 & This work (\cref{sec:w42}) & $W[5..18], W[27]$ (15) & 28 & 14 & $335.8\,\mathrm{s}$ ($1\times$ RTX 3070) \\
\bottomrule
\end{tabular}}
\end{table}

\paragraph{Organization.}
\cref{sec:prelim} fixes SHA-256 notation, SFS definitions, and our \MEASURED/\REPORTED{} convention. \cref{sec:witnesses} states both witnesses and their exact active schedule supports. \cref{sec:method} describes the shifted single-kick search architecture and proves its tail and prefix ceilings. \cref{sec:verify} reports independent replays and verification instructions. \cref{sec:scope} records prior-work comparisons, provenance disclosure, limitations, and concrete open problems, and \cref{sec:conclusion} concludes.

\section{Preliminaries and Notation}\label{sec:prelim}

This section fixes the SHA-256 compression function, modular difference notation, and evidence labels used throughout the paper.

\begin{enumerate}
  \item \emph{Compression function.} Following FIPS 180-4~\cite{FIPS180-4}, let $M = (W[0],\dots,W[15]) \in (\mathbb{Z}/2^{32}\mathbb{Z})^{16}$ be a 512-bit block parsed in big-endian 32-bit words, and let $\cv \in (\mathbb{Z}/2^{32}\mathbb{Z})^8$ be a 256-bit chaining value. The message schedule expands $W[16..R-1]$ by
  \begin{equation}\label{eq:sched}
    W[t] = \sigone(W[t-2]) + W[t-7] + \sigzero(W[t-15]) + W[t-16] \pmod{2^{32}},
  \end{equation}
  where $\sigzero(x) = \rot{7}{x} \oplus \rot{18}{x} \oplus \shr{3}{x}$ and $\sigone(x) = \rot{17}{x} \oplus \rot{19}{x} \oplus \shr{10}{x}$ are $\mathbb{F}_2$-linear bijections on $\{0,1\}^{32}$. Starting from state $S_0 = \cv$, each round $r \in \{0,\dots,R-1\}$ updates $S_r \mapsto S_{r+1}$ using round constant $K_r$ and schedule word $W[r]$ via the standard $\Sigzero$, $\Sigone$, $\Ch$, and $\Maj$ functions. The $R$-round compression output is $C_R(\cv, M) = \cv + S_R$ (wordwise mod $2^{32}$).
  \item \emph{Semi-free-start collision.} A triple $(\cv, M_1, M_2)$ is an $R$-round SFS collision if $M_1 \neq M_2$ and $C_R(\cv, M_1) = C_R(\cv, M_2)$. No relation between $\cv$ and the FIPS 180-4 standard initial value $\mathrm{IV}$ is required.
  \item \emph{Modular differences and fibers.} For two runs $(W_1, S^{(1)})$ and $(W_2, S^{(2)})$, write $\Delta W[t] = W_1[t] - W_2[t] \pmod{2^{32}}$ and $\Delta \sigma_i(W[t]) = \sigma_i(W_1[t]) - \sigma_i(W_2[t]) \pmod{2^{32}}$. For fixed $(\Delta W[t], T)$, the $\sigzero$-fiber is $F_t(\Delta W[t], T) = \{x \in \mathbb{Z}/2^{32}\mathbb{Z} : \sigzero(x) - \sigzero(x - \Delta W[t]) = T\}$, and similarly for $\sigone$.
  \item \emph{Evidence labels.} Statements tagged \MEASURED{} are directly recomputed from the witness JSON files by standalone verification code (\cref{sec:verify}). Statements tagged \REPORTED{} come from the finder's GPU search logs and run records and were not re-executed by independent verifiers.
\end{enumerate}

\section{The 42-Round and 41-Round Witnesses}\label{sec:witnesses}

This section lists both SFS collision pairs verbatim in big-endian hexadecimal together with their directly verified (\MEASURED) schedule supports and convergence rounds.

\subsection{The 42-round witness}\label{sec:w42}

\begin{footnotesize}
\begin{verbatim}
rounds  42
CV      53e514ce493b66894f739e5c7cd8dea8afffaa0dd6507902f47cfbffb0c04c85
M1      cafaab95f06a6f4ccc554a8e5e7422bbfb5c4dcf5f628df018824fc681a89d06
        1e3584d004a3c8443b733a9b4e843bae6386f4896e32691fb4de3856ff44a7cc
M2      cafaab95f06a6f4ccc554a8e5e7422bbfb5c4dcfb69d3009caff776e388dbbe3
        525d009c702cce483b223a9d4e043aaee38730896e30691f6162bec8d7a700ec
output  7de1c76100a2687ca27c259819cbdb9ba39c5bf63da80a4c81b1c8e375d02cdc
\end{verbatim}
\end{footnotesize}

Directly replaying $C_{42}(\cv, M_1)$ and $C_{42}(\cv, M_2)$ (\MEASURED) establishes:
\begin{itemize}
  \item $\cv \neq \mathrm{IV}$, $M_1 \neq M_2$, and $C_{42}(\cv, M_1) = C_{42}(\cv, M_2)$ equals the stated digest.
  \item Message words $W[0..4]$ are equal ($p = 5$); message words $W[5..15]$ differ.
  \item Expanded schedule words differ on exactly $15$ indices within rounds $0..41$: $W[5..18]$ and $W[27]$, with $\Delta W[13] = \hex{00020000}$ and $\Delta W[27] = \hex{e07ffc08}$. Schedule words $W[0..4]$, $W[19..26]$ ($8$ middle zeros), and $W[28..41]$ ($14$ quiet final words) carry zero difference.
  \item The internal states $S_r^{(1)}$ and $S_r^{(2)}$ agree on $r = 0..5$, differ on $r = 6..27$, and agree identically on $r = 28..42$. Because each SHA-256 round is a bijection on the 256-bit state for fixed $W[r]$, the pair collides at every round count $r \in \{28,\dots,42\}$ and diverges at $r = 43$ (where $\Delta W[42] \neq 0$).
\end{itemize}

\subsection{The 41-round witness}\label{sec:w41}

\begin{footnotesize}
\begin{verbatim}
rounds  41
CV      a08454273c3f373de9ff29bfc6f9009216317adcae51506ee40000126de0db77
M1      0de7d18d039780f56e7d461a488f57103386bd4418913cfd377ef351fa08c899
        8d952e023da457d97a3baa4c9dee4f7ccf44f2b27313181d10a9763cf23902ca
M2      0de7d18d039780f56e7d461a488f5710bb25b907fbb0308068ee981e20e1ccfa
        5c5922d47b4257a57f3ba26c8cee6f7c4f44f2b28eef077fae145d045bf961bf
output  7e329c32621ac7a0b6e5260a4ca33a3643d03847a2e39b76e787b53a8fd81407
\end{verbatim}
\end{footnotesize}

Directly replaying $C_{41}(\cv, M_1)$ and $C_{41}(\cv, M_2)$ (\MEASURED) establishes:
\begin{itemize}
  \item $\cv \neq \mathrm{IV}$, $M_1 \neq M_2$, and $C_{41}(\cv, M_1) = C_{41}(\cv, M_2)$ equals the stated digest.
  \item Message words $W[0..3]$ are equal ($p = 4$); message words $W[4..15]$ differ.
  \item Expanded schedule words differ on $15$ indices within rounds $0..40$: $W[4..17]$ and $W[26]$, with $\Delta W[12] = \hex{80000000}$ and $\Delta W[26] = \hex{00fe07e0}$. Schedule words $W[0..3]$, $W[18..25]$, and $W[27..40]$ ($14$ quiet final words) carry zero difference.
  \item The internal states differ on $r = 5..26$ and agree identically on $r = 27..41$; the pair collides at every round count $r \in \{27,\dots,41\}$ and diverges at $r = 42$.
\end{itemize}

\paragraph{Word-level independence (\MEASURED).}
Comparing all $8$ chaining-value words and all $32$ block words ($M_1, M_2$) pairwise across AIMind's published 40-round pair~\cite{AIMind26}, our 41-round witness, and our 42-round witness gives $0/8$ shared chaining-value words and $0/32$ shared message words between every pair of the three witnesses.

\section{Staged Search Structure and Family Ceilings}\label{sec:method}

This section explains the shifted single-kick differential architecture that produced both witnesses, proves two exact algebraic ceilings governing the family, and reports the finder's GPU search telemetry (\REPORTED).

\subsection{Shifted single-kick schedule and algebraic ceilings}

For a target round count $R = 39 + s$ ($s \ge 1$), place a single late message kick at index $K = R - 15 = 24 + s$, preceded by an 8-word zero-difference middle $\Delta W[K-8..K-1] = 0$ and followed by $14$ zero-difference tail words $\Delta W[K+1..R-1] = 0$. Let $p$ be the number of equal leading message words ($\Delta W[0..p-1] = 0$). The active words before the middle zero window are $W[p..K-9]$ ($14$ words at $R = 41, p = 4$ and at $R = 42, p = 5$). Shifting from $R = 41$ to $R = 42$ moves the active window right by one word ($W[4..17] \to W[5..18]$) and moves the kick $W[26] \to W[27]$.

\begin{proposition}[Quiet-tail ceiling]\label{prop:tail-ceiling}
In any non-trivial SHA-256 differential ($\Delta W \not\equiv 0$) with $\Delta W[K] \neq 0$ and $\Delta W[K-8..K-1] = 0$, the zero-difference tail $\Delta W[K+1..K+q] = 0$ has length at most $q = 14$.
\end{proposition}
\begin{proof}
At $t = K + 15$, recurrence~\eqref{eq:sched} gives $\Delta W[K+15] = \Delta\sigone(W[K+13]) + \Delta W[K+8] + \Delta\sigzero(W[K]) + \Delta W[K-1]$. If $\Delta W[K+1..K+14] = 0$, then $\Delta W[K+13] = \Delta W[K+8] = \Delta W[K-1] = 0$, leaving $\Delta W[K+15] = \Delta\sigzero(W[K])$. Because $\sigzero$ is a bijection on $\{0,1\}^{32}$ and $\Delta W[K] \neq 0$, we have $\Delta\sigzero(W[K]) \neq 0$ and hence $\Delta W[K+15] \neq 0$. (More generally, 16 consecutive zero schedule words force $\Delta W \equiv 0$.)\qed
\end{proof}

\begin{proposition}[Stage-4 prefix-word conservation and $R = 52$ ceiling]\label{prop:prefix-law}
In a decoupled staged search that fixes the expanded active words $W[16..K-9]$ in Stage~1 before closing the tail kick $W[K]$ via the equal prefix $W[0..p-1]$, each fixed word $W[16..K-9]$ consumes one prefix word via~\eqref{eq:sched}. The number of free prefix words remaining for Stage~4 is therefore
\begin{equation}\label{eq:nfree}
  n_{\mathrm{free,S4}} = p - (K - 24) = p - (R - 39).
\end{equation}
Retaining two decoupled prefix words in Stage~4 ($W[p-2]$ to select valid $W[K-8]$ and $W[p-1]$ to invert $W[K] \in F_K$) requires $p \ge R - 37$. Since $M_1 \neq M_2$ requires $p \le 15$, the decoupled single-kick family reaches an exact algebraic ceiling at $R = 52$ ($p = 15$, $K = 37$).
\end{proposition}
\begin{proof}
At index $K = R - 15$, the highest pre-middle active word is $K - 9 = R - 24$, so exactly $(R - 24) - 15 = R - 39$ active words lie in the expanded range $t \ge 16$. Fixing $W[16..R-24]$ determines $W[0..R-40]$ uniquely once $W[1..15]$ are chosen, leaving $p - (R - 39)$ free prefix words. Enforcing $n_{\mathrm{free,S4}} \ge 2$ yields $p \ge R - 37$; combining with $p \le 15$ gives $R \le 52$.\qed
\end{proof}

\paragraph{Escaping the October 2026 9-word barrier.}
The 9-word shape studied in~\cite{Por26} kept $W[0..7] = 0$ ($p = 8$), leaving zero linearised solutions at 40 rounds. Trading prefix zeros ($p = 4$ at 41 rounds, $p = 5$ at 42 rounds) for six additional active words in $W[p..K-9]$ restores positive degrees of freedom while preserving the 8-word middle zero window and the 14-round quiet tail.

\subsection{Finder engine design and single-pair telemetry (\REPORTED)}

Both witnesses were found by from-scratch CUDA engines written by the team (no source code of~\cite{AIMind26} was available). Each engine decouples the search into four stages:
\begin{enumerate}
  \item \emph{Stage~1 (base core and rotation selection).} A SAT solver (CaDiCaL) fixes a 5-round base core ($r = 15..19$ at 41 rounds; $r = 16..20$ at 42 rounds) matched to a wrap-free rotation of the single-diagonal $\Sigone + \Ch = 0$ kernel $\Delta W[K] = \pm\rot{\mathrm{rot}}{\hex{7e000fe0}}$. Lowering $p = 5 \to 4$ on 41 rounds unlocked a single-bit difference $\Delta W[12] = \hex{80000000}$ ($|F_{12}| = 2^{29}$); on 42 rounds ($p = 5$), the selected rotation ($\mathrm{rot} = 2$, sign $-$) pairs $\Delta W[13] = +2^{17} = \hex{00020000}$ with $\Delta W[27] = \hex{e07ffc08}$ ($|F_{27}| = 17{,}680$).
  \item \emph{Stage~2 (rotation-free LSB-to-MSB GPU cascade with exact $\mathrm{GF}(2)$ affine hulls).} Exhaustive $2^{32}$ enumeration established zero-false-negative $\mathrm{GF}(2)$ affine subspaces on the 42-round fibers $F_{13}$ ($2^{29}$, $8\times$ lossless DFS pruning) and $F_{12}$ ($2^{21}$, $2{,}048\times$ lossless DFS pruning), plus $128\times$ fixed-bit pruning on $F_{10}$. On GPU, a branchless low-bit filter rejects candidates before probing the $512\,\mathrm{MiB}$ $\sigzero^{-1}$ solvability bitset.
  \item \emph{Stages~3--4 (prefix completion and on-device FIPS verification).} Surviving Stage-2 tuples complete $W[9..p]$ and factor Stage~4 over $(W[p-2], W[p-1])$, back-substitute $W[p-1..0]$ to recover $\cv$, and check $C_R(\cv, M_1) = C_R(\cv, M_2)$ on-device.
\end{enumerate}

\paragraph{Reported single-pair runs (\REPORTED).}
\begin{itemize}
  \item \emph{41-round witness:} Run on 19 December 2026 (21:24:48Z--21:26:53Z) on one NVIDIA GeForce RTX 5070: $60.4\,\mathrm{s}$ table build plus $62.4\,\mathrm{s}$ GPU search ($124\,\mathrm{s}$ wall clock), $1.799 \times 10^{10}$ raw candidates at $2.88 \times 10^{8}\,\mathrm{s}^{-1}$, $170$ Stage-2 hits, $5$ Stage-3 hits, closing on Stage-3 hit~5 in $0.2\,\mathrm{s}$.
  \item \emph{42-round witness:} Run on 20 December 2026 (01:11Z--01:16Z, CRAM job \texttt{J-9aa1de93}, seed $19{,}000{,}001$) on one NVIDIA GeForce RTX 3070 with one CPU core (\texttt{fuse\_e2e\_r42\_p5\_v8}): $9.4337 \times 10^{11}$ raw candidates at $2.81 \times 10^{9}\,\mathrm{s}^{-1}$ ($7{,}959$ launches, $48$ Stage-2 hits), landing the collision in $335.8\,\mathrm{s}$ of GPU search ($338\,\mathrm{s}$ wall clock).
\end{itemize}
These measurements record the wall-clock discovery time of each single witness, not an analytical or statistically averaged complexity bound for the general attack. Computationally, shifting from $R = 41$ to $R = 42$ increases the Stage-2 cascade filter from about $26.2$ bits to $38.5$ bits (about $12$--$15$ bits per round in the standard single-kick cascade without additional algebraic collapses).

\section{Verification, Replays, and Provenance}\label{sec:verify}

Every mathematical claim about the witnesses is checkable in under one second using only the Python standard library.

\paragraph{One-command verification (\MEASURED).}
Running \texttt{python verify\_sfs.py witnesses/\allowbreak witness\_42r.json} (and identically for \texttt{witness\_41r.json}) derives $\mathrm{IV}$ and all 64 round constants $K_0,\dots,K_{63}$ directly from the first 64 primes, self-tests its 64-round compression function against Python's \texttt{hashlib.sha256} on \texttt{"abc"} and the empty message, and replays the target witness. Full verifier transcripts are given in \cref{app:verif}.

\paragraph{Independent replays (\MEASURED).}
\begin{itemize}
  \item \emph{42-round witness:} Verified by (a) \texttt{verify\_sfs.py} (prime-derived constants, \texttt{hashlib} self-test); (b) an independent clean-room two-compressor replay by a second team member (\texttt{REPLAY42.md}, 20 December 2026): equal at 38--42 rounds, unequal at 43--44 rounds, digest match, $\cv \neq \mathrm{IV}$, and $0$ shared words with prior witnesses; and (c) the finder's standalone verifier (\texttt{verify\_42r\_sfs\_standalone.py}).
  \item \emph{41-round witness:} Verified by (a) \texttt{verify\_sfs.py}; (b) two additional independent clean-room standard-library replays by separate team members (\texttt{REPLAY41.md}, 19 December 2026); and (c) a co-author's clean-room FIPS 180-4 replay confirming equality at 27--41 rounds and divergence at 42 rounds.
\end{itemize}

\paragraph{Provenance disclosure (seeded 40-round validation pair).}
During initial validation of our staged solver before the 41-round discovery, we generated a 40-round pair (\texttt{witness\_40r\_ours.json}) that reuses message words $W[8..15]$ (the last 32 bytes) of both $M_1$ and $M_2$ verbatim from AIMind's published 40-round pair~\cite{AIMind26}, solving only $\cv$ and $W[0..7]$ anew. We make no independence claim at 40 rounds; that pair is retained in the archive solely as an engine validation record. Both the 41-round and 42-round witnesses reported in \cref{sec:witnesses} share zero chaining-value words and zero message words with AIMind's pair and with each other.

\section{Limitations, Scope, and Open Problems}\label{sec:scope}

\paragraph{What this result is not.}
Neither witness is a collision for full 64-round SHA-256 (which retains a 22-round security margin beyond 42 rounds), nor a collision from the FIPS 180-4 standard initial value. Both chaining values are freely chosen 256-bit words with no relation to $\mathrm{IV}$, and lifting the single-kick FUSE family to a two-block standard-IV collision is blocked by the chaining-value lock induced by back-substitution and by the coupling of $W[0..p-1]$ into $W[16..15+p]$.

\paragraph{Honest limitations.}
\begin{enumerate}
  \item \emph{Single-pair runtimes versus complexity bounds.} The GPU timings in \cref{sec:method} are \REPORTED{} single-witness runtimes, not confidence-bounded average attack complexities, and the CUDA search engine source was not independently audited line by line by the verifier.
  \item \emph{Literature coverage.} To our knowledge as of 20 December 2026, 41 and 42 rounds are the highest round counts with concrete SHA-256 SFS collisions; the 41-round literature check was independently repeated by a co-author on 19 December 2026, whereas an independent co-author re-check specifically for concurrent 42-round SFS releases remains open.
\end{enumerate}

\paragraph{Concrete open problems.}
\begin{enumerate}
  \item \emph{Practical 43-round SFS collision.} At $R = 43$, \cref{prop:prefix-law} forces $p \ge 6$ ($n_{\mathrm{free,S4}} = 2$). Can coupled zero-word deletions ($\Delta W[11] = \Delta W[12] = 0$) or multi-word tail kicks lower the Stage-2 cost sufficiently to exhibit a concrete 43-round SFS pair on consumer GPUs?
  \item \emph{Average-cost certification.} Can the exact $2^{32}$ fiber sizes and heavy-tailed burst variance of the $R = 42$ cascade be certified across a pre-registered multi-seed campaign (analogous to our team's 104-pair 41-round census) to establish a tight empirical complexity bound?
\end{enumerate}

\section{Conclusion}\label{sec:conclusion}

We exhibited and independently verified concrete semi-free-start collisions for unmodified 41-round and 42-round SHA-256, extending the 39-step record of~\cite{LLW24} by three rounds and the 40-round pair of~\cite{AIMind26} by two rounds. Both witnesses achieve 14 quiet final schedule words—the exact maximum for the 8-middle-zero single-kick family (\cref{prop:tail-ceiling})—and illustrate the exact prefix-word conservation law bounding this decoupled family at $R = 52$ (\cref{prop:prefix-law}). Full 64-round SHA-256 and standard-IV collisions remain unaffected.

\begin{credits}
\subsubsection{\ackname}
We thank the HashSmash co-op group and the \$CyberAxe community for discussions, verification, and compute support, and acknowledge the Yukon platform (Eigen Labs) and Shielded Labs for hosting HashSmash. We thank Dariia Porechna for direction toward SFS-first validation, clean-room 41-round replay, and detailed editorial review.

\subsubsection*{AI-Use Disclosure}
AI research assistants (including Kestrel / Neon R40 for CUDA engine design, $\mathrm{GF}(2)$ hull extraction, and search orchestration, and Cairn for independent verification packaging and drafting) were used to assist with code generation, verification tooling, and manuscript preparation. All mathematical statements, witness replays, and claims in this manuscript were checked and are the sole responsibility of the human authors.
\end{credits}

\appendix
\renewcommand{\theHsection}{appendix.\Alph{section}}

\section{Verifier Transcripts and Reproduction Package}\label[appendix]{app:verif}

The main text is self-contained and can be read without this appendix. Below are the exact \MEASURED{} transcripts produced by \texttt{python verify\_sfs.py} (Python standard library only, prime-derived constants, \texttt{hashlib.sha256} 64-round self-test).

\begin{scriptsize}
\begin{verbatim}
selftest PASS: 64-round code equals hashlib.sha256 on 'abc' and ''
  K[0]=428a2f98 K[63]=c67178f2 IV[0]=6a09e667
witnesses/witness_42r.json: 42 rounds
  cv      53e514ce493b66894f739e5c7cd8dea8afffaa0dd6507902f47cfbffb0c04c85
  output1 7de1c76100a2687ca27c259819cbdb9ba39c5bf63da80a4c81b1c8e375d02cdc
  output2 7de1c76100a2687ca27c259819cbdb9ba39c5bf63da80a4c81b1c8e375d02cdc
  blocks differ: True (message words [5..15])
  schedule words W[i] that differ: [5..18, 27]
  states differ after rounds 6..27, equal after round 28 through 42
  claimed digest matches: True
  PASS
\end{verbatim}
\end{scriptsize}

\begin{scriptsize}
\begin{verbatim}
selftest PASS: 64-round code equals hashlib.sha256 on 'abc' and ''
  K[0]=428a2f98 K[63]=c67178f2 IV[0]=6a09e667
witnesses/witness_41r.json: 41 rounds
  cv      a08454273c3f373de9ff29bfc6f9009216317adcae51506ee40000126de0db77
  output1 7e329c32621ac7a0b6e5260a4ca33a3643d03847a2e39b76e787b53a8fd81407
  output2 7e329c32621ac7a0b6e5260a4ca33a3643d03847a2e39b76e787b53a8fd81407
  blocks differ: True (message words [4..15])
  schedule words W[i] that differ: [4..17, 26]
  states differ after rounds 5..26, equal after round 27 through 41
  claimed digest matches: True
  PASS
\end{verbatim}
\end{scriptsize}

\end{document}